\documentclass[%
 reprint,
superscriptaddress,
 amsmath,amssymb,
 aps,
pra,
floatfix,
]{revtex4-2}

\usepackage{braket}
\usepackage{graphicx}
\usepackage{dcolumn}
\usepackage{bm}

\begin{document}

\preprint{APS/123-QED}

\title{Quantum emitters in dispersive and absorbing environments:\\A non-Markovian quantum state diffusion approach} 

\author{Joel Ruusuvuori}
\affiliation{
 Department of Physics and Astronomy, University of Turku, FI-20014, Finland
}
\author{Sebastian Toivonen}
\email{smtoiv@utu.fi}
\affiliation{
 Department of Physics and Astronomy, University of Turku, FI-20014, Finland
}
\author{Kimmo Luoma}
\email{ktluom@utu.fi}
\affiliation{
 Department of Physics and Astronomy, University of Turku, FI-20014, Finland
}

\begin{abstract}
The quantization of electromagnetic fields in arbitrary dispersing and absorbing material media is a longstanding problem in quantum electrodynamics with immediate technological applications. The framework of macroscopic quantum electrodynamics offers rigorous methods of field quantization that are, in principle, applicable to any media. However, many approaches based on it are difficult to apply in practice due to relying on explicit computations of the dyadic Green's function. Here, we introduce a new approach by utilizing the formalism of non-Markovian quantum state diffusion, such that the bath correlation function can be computed without the need of computing the dyadic Green's function. As a proof-of-concept of our approach, we solve the dynamics of a harmonic oscillator embedded in a homogeneous material medium and compare the results to those obtained from the corresponding Heisenberg equations of motion.
\end{abstract}

\maketitle

\section{Introduction}
Studying the dynamics of quantum emitters embedded in dispersive and absorbing material bodies is of great interest for designing nanophotonic devices with uses in quantum networking, information processing, and related technologies \cite{mantynen_singlephoton_2018,nguyen_quantum_2019,gonzalez-tudela_subwavelength_2015,imamoglu_quantum_1999,douglas_quantum_2015}. A number of different approaches have been proposed for this purpose \cite{imamoglu_stochastic_1994,garraway_nonperturbative_1997,dalton_theory_2001,waks_cavity_2010,gonzalez-tudela_theory_2013,franke_quantization_2019,lentrodt_ab_2020,scheel_macroscopic_2009,yao_ultrahigh_2009,asenjo-garcia_atom-light_2017,feist_macroscopic_2020,medina_few-mode_2021}, but their practical applicability is highly dependent on the properties of the material environment, namely its geometry and losses. Many of the more successful approaches are based on the formal and powerful theory of macroscopic quantum electrodynamics (QED), in which the properties of the material are encoded in the dyadic Green's function. However, other than for simple material geometries, the explicit computation of the Green's function is highly nontrivial. Thus, the methods that rely explicitly on the Green's function are not necessarily suitable for studying many realistic nanophotonic systems with complicated material geometries. An interesting method that does not require the explicit computation of the Green's function is the quasinormal mode (QNM) method \cite{franke_quantization_2019,gustin_dissipation_2026}, which allows the full quantized electromagnetic (EM) field to be approximately described by a small set of lossy modes. However, it relies heavily on being able to select just a few modes, which is not always possible.

In this article, we propose a new approach for calculating the dynamics of an electric dipole coupled to the quantized field of a dispersive and absorbing medium. Our approach is based on macroscopic QED, and the proof-of-concept which we present here requires the dyadic Green's function. We employ the formalism of non-Markovian quantum state diffusion (NMQSD)~\cite{diosi_non-markovian_1998}, which allows us to represent the quantized (EM) field as a stochastic environment coupled to the quantum system of interest. The relevant information about the EM environment needed by NMQSD is encoded in the bath correlation function, which can be extracted from the dyadic Green's function. We suggest an alternative approach, where the explicit computation of the Green's function is not necessary.

We start in Sec. \ref{mQED} by introducing the framework of macroscopic QED. The quantized macroscopic EM field is then coupled linearly to a dipole emitter, providing a model that can be studied with the NMQSD formalism. In Sec. \ref{NMQSD} we give the general forms of the NMQSD equations applicable to a large range of problems. As an elementary proof-of-concept of our approach, we study in Sec. \ref{osc} the special case of a harmonic oscillator embedded in a homogeneous material medium by solving the NMQSD equations and comparing the results to those obtained from the corresponding Heisenberg equations of motion. Conclusions and final remarks are given in Sec. \ref{conclusions}.
\section{Macroscopic quantum electrodynamics\label{mQED}}
\subsection{Quantization of the medium assisted field}
We give an overview of the quantization scheme presented in \cite{vogel_quantum_2006,scheel_macroscopic_2009}. For simplicity, we will restrict to electrically interacting isotropic linear media. A generalization to include magnetically interacting media is straightforward. The classical macroscopic Maxwell's equations are given as
\begin{align}
    \nabla\cdot \mathbf{D}(\mathbf{r},t)&=\rho_N(\mathbf{r},t),\label{maxwell_first} \\
    \nabla \cdot \mathbf{B}(\mathbf{r},t)&=0, \\
    \nabla \times\mathbf{E}(\mathbf{r},t)&=-\frac{\partial\mathbf{B}(\mathbf{r},t)}{\partial t}, \\
    \nabla \times\mathbf{H}(\mathbf{r},t)&=\frac{\partial\mathbf{D}(\mathbf{r},t)}{\partial t}+\mathbf{j}_N(\mathbf{r},t),\label{maxwell_last}
\end{align}
with the constitutive relations
\begin{align*}
    \mathbf{D}(\mathbf{r},t)&=\varepsilon_0\mathbf{E}(\mathbf{r},t)+\mathbf{P}(\mathbf{r},t),\\
    \mathbf{H}(\mathbf{r},t)&=\frac{1}{\mu_0\mu}\mathbf{B}(\mathbf{r},t),
\end{align*}
where the polarization field is 
\begin{align*}
    \mathbf{P}(\mathbf{r}, t) &= \varepsilon_{0} \int_{0}^{\infty} d\tau\, \chi(\mathbf{r}, \tau) \mathbf{E}(\mathbf{r}, t - \tau),
\end{align*}
and $\chi(\mathbf{r},\omega)$ is the electric susceptibility. In (\ref{maxwell_first}) and (\ref{maxwell_last}) we also introduced the stochastic noise charge density $\rho_N(\mathbf{r},t)$ and the noise current density $\mathbf{j}_N(\mathbf{r},t)$, which can be expressed in terms of a noise polarization field $\mathbf{P}_N(\mathbf{r},t)$ as $\rho_N(\mathbf{r},t)=-\nabla\cdot\mathbf{P}_N(\mathbf{r},t)$ and $\mathbf{j}_N(\mathbf{r},t)=\frac{d}{dt}\mathbf{P}_N(\mathbf{r},t)$. These noise sources are essential in our quantization scheme and guarantee consistency with the fluctuation dissipation theorem.

In order to quantize the macroscopic EM fields, we introduce the bosonic vector field annihilation and creation operators $\mathbf{\hat{f}}(\mathbf{r},\omega)$ and $\mathbf{\hat{f}}^\dagger(\mathbf{r},\omega)$, obeying the standard commutation relations
\begin{align*}
    [\hat{f}_k(\mathbf{r},\omega),\hat{f}_{k'}^\dagger(\mathbf{r'},\omega')]&=\delta_{kk'}\delta(\mathbf{r}-\mathbf{r'})\delta(\omega-\omega'),\\
    [\hat{f}_k(\mathbf{r},\omega),\hat{f}_{k'}(\mathbf{r'},\omega')]&=0.
\end{align*}
The quantization of the fields can be achieved by defining the frequency domain noise polarization operator as
\begin{align*}
    \mathbf{\hat{P}}_N(\mathbf{r},\omega)=i\sqrt{\frac{\hbar\varepsilon_0}{\pi}\operatorname{Im}\varepsilon(\mathbf{r},\omega)}\,\mathbf{\hat{f}}(\mathbf{r},\omega),
\end{align*}
where $\varepsilon(\mathbf{r},\omega)=1+\int_0^\infty d\tau\,\chi(\mathbf{r},\tau)e^{i\omega \tau}$ is the relative electric permittivity. The Schrödinger picture electric field operator is then given as
\begin{align*}
    \mathbf{\hat{E}}(\mathbf{r})=\int_0^\infty d\omega\,\mathbf{\hat{E}}(\mathbf{r},\omega) +\text{h.c.},
\end{align*}
where
\begin{align}
    \mathbf{\hat{E}}(\mathbf{r},\omega)=\int d^3\mathbf{r'}\,\mathbf{G}^e(\mathbf{r},\mathbf{r'},\omega)\cdot\mathbf{\hat{f}}(\mathbf{r'},\omega),\label{quant_elec}
\end{align}
and
\begin{align*}
    \mathbf{G}^e(\mathbf{r},\mathbf{r'},\omega)=i\mu\frac{\omega^2}{c^2}\sqrt{\frac{\hbar}{\pi\varepsilon_0}\operatorname{Im}\varepsilon(\mathbf{r'},\omega)}\,\mathbf{G}(\mathbf{r},\mathbf{r'},\omega).
\end{align*}
$\mathbf{G}(\mathbf{r},\mathbf{r'},\omega)$ is the dyadic Green's function. All of the field operator commutation relations turn out to be exactly the same as in regular vacuum QED, which follows from the properties of the dyadic Green's function. The Hamiltonian for the medium assisted field can be written as
\begin{align}
    \hat{H}_B=\int_0^\infty d\omega\int d^3\mathbf{r}\,\hbar\omega\mathbf{\hat{f}}^\dagger(\mathbf{r},\omega)\cdot\mathbf{\hat{f}}(\mathbf{r},\omega).\label{field_ham}
\end{align}
\subsection{Thermal statistics\label{thermal_stats}}
The thermal statistics of the field operators may be calculated from those of the dynamical variables $\mathbf{\hat{f}}(\mathbf{r},\omega)$ and $\mathbf{\hat{f}}^\dagger(\mathbf{r},\omega)$. The density operator of the equilibrium thermal state with temperature $T$ is given as
\begin{align*}
    \hat{\rho}_T=\frac{e^{-\beta\hat{H}_B}}{\operatorname{tr}[e^{-\beta\hat{H}_B}]},
\end{align*}
where $\beta=1/k_BT$, with $k_B$ being the Boltzmann constant. The thermal expectation values $\langle\dots\rangle_T=\operatorname{tr}[\dots\hat{\rho}_T]$ of the dynamical variables are given as
\begin{align*}
    \langle\mathbf{\hat{f}}(\mathbf{r},\omega)\rangle_T&=\mathbf{0}, \\
    \langle\mathbf{\hat{f}}(\mathbf{r},\omega)\otimes\mathbf{\hat{f}}(\mathbf{r'},\omega')\rangle_T&=\mathbf{0}, \\
    \langle\mathbf{\hat{f}}^\dagger(\mathbf{r},\omega)\otimes\mathbf{\hat{f}}(\mathbf{r'},\omega')\rangle_T&=\bar{n}_T(\omega)\delta(\mathbf{r}-\mathbf{r'})\delta(\omega-\omega')\mathbf{1}, \\
    \langle\mathbf{\hat{f}}(\mathbf{r},\omega)\otimes\mathbf{\hat{f}}^\dagger(\mathbf{r'},\omega')\rangle_T&=(\bar{n}_T(\omega)+1)\delta(\mathbf{r}-\mathbf{r'})\delta(\omega-\omega')\mathbf{1},
\end{align*}
where $\otimes$ denotes the dyadic product of 3D vectors \cite{tai_dyadic_1994}. The average photon number of the thermal state with the frequency $\omega$ is $\bar{n}_T(\omega)=(e^{\beta\hbar\omega}-1)^{-1}$. The statistics of the electric field are then found with (\ref{quant_elec}). For the purposes of NMQSD in Sec. \ref{NMQSD}, we will need the time domain correlation function evaluated at a fixed location $\mathbf{r}$ for the freely evolving electric field operator, which is given as
\begin{align}
    \boldsymbol{\alpha}(\tau)=\langle\mathbf{\hat{E}}(\mathbf{r},t)\otimes\mathbf{\hat{E}}(\mathbf{r},s)\rangle_T=\int_{-\infty}^\infty d\omega\,\mathbf{J}(\omega)e^{-i\omega \tau},\label{qcf}
\end{align}
where $\tau=t-s$ and
\begin{align*}
    \mathbf{J}(\omega)=\frac{\hbar\mu^2}{2\pi\varepsilon_0c^2}\omega^2\operatorname{Im}\mathbf{G}(\omega)\left(\coth\left(\frac{\beta\hbar\omega}{2}\right)+1\right).
\end{align*}
For notational simplicity we omit the $\mathbf{r}$ dependence in $\boldsymbol{\alpha}(\tau),\, \mathbf{J}(\omega)$ and $\mathbf{G}(\omega)$. We may study the classical limit of the fields by considering high temperatures with $\beta\approx0$ or by formally putting $\hbar\rightarrow0$, leading to the expression for the classical spectral density
\begin{align*}
    \mathbf{J}(\omega)\rightarrow\mathbf{J}_c(\omega)=\frac{\mu^2}{\pi\varepsilon_0c^2\beta}\omega\operatorname{Im}\mathbf{G}(\omega),
\end{align*}
from which we immediately see that the quantum spectral density can be written in terms of the classical one as
\begin{align}
    \mathbf{J}(\omega)=\frac{\beta\hbar\omega}{1-e^{-\beta\hbar\omega}}\mathbf{J}_c(\omega).
\end{align}
This can also be written in time domain for the correlation function as
\begin{align}
    \boldsymbol{\alpha}(\tau)&=\frac{i\beta\hbar\frac{d}{d\tau}}{1-\exp\left(-i\beta\hbar\frac{d}{d\tau}\right)}\boldsymbol{\alpha}_c(\tau)\nonumber \\
    &=\sum_{n=0}^\infty\frac{(i\beta\hbar)^{n}B_n}{n!}\left(\frac{d}{d\tau}\right)^{n}\boldsymbol{\alpha}_c(\tau)\nonumber \\
    &=\boldsymbol{\alpha}_c(\tau)+\frac{i\beta\hbar}{2}\frac{d}{d\tau}\boldsymbol{\alpha}_c(\tau)+\frac{(i\beta\hbar)^2}{12}\frac{d^2}{d\tau^2}\boldsymbol{\alpha}_c(\tau)+\cdots,\label{approx}
\end{align}
where $B_n$ are Bernoulli numbers and the classical correlation function is
\begin{align*}
    \boldsymbol{\alpha}_c(\tau)=\langle\mathbf{E}(\mathbf{r},t)\otimes\mathbf{E}(\mathbf{r},s)\rangle_c=\int_{-\infty}^\infty d\omega\,\mathbf{J}_c(\omega)e^{-i\omega \tau},
\end{align*}
where $\mathbf{E}$ is the freely evolving classical electric field and $\langle\dots\rangle_c$ denotes the classical expectation value. Thus, we may find the quantum correlation function $\boldsymbol{\alpha}$ approximately with the corresponding classical one $\boldsymbol{\alpha}_c$, using the series expansion (\ref{approx}), provided that it converges, which requires $|\beta\hbar\omega|<2\pi$, which is a limitation of this direct time domain approach. The classical correlation function can be found directly from the classical Maxwell's equations (\ref{maxwell_first})-(\ref{maxwell_last}) by generating realizations of the classical noise polarization $\mathbf{P}_N(\mathbf{r},t)$, which gives the noise charge $\rho_N(\mathbf{r},t)$ and the noise current $\mathbf{j}_N(\mathbf{r},t)$. The noise polarization has the correlations
\begin{align*}
    &\langle\mathbf{P}_N(\mathbf{r},t)\otimes\mathbf{P}_N(\mathbf{r'},s)\rangle_c\nonumber \\
    &=\frac{2\varepsilon_0}{\pi\beta}\delta(\mathbf{r}-\mathbf{r'})\mathbf{1}\int_0^\infty d\omega\,\frac{1}{\omega}\operatorname{Im}\varepsilon(\mathbf{r},\omega)\cos(\omega(t-s)).
\end{align*}
For each realization of it, we can solve the corresponding realization of the electric field from the Maxwell's equations. The classical correlation function is then found after propagating many realizations of the field and analyzing their statistics. Solving the electric field directly from Maxwell's equations is generally simpler than computing the dyadic Green's function, which suggests the possibility that the above method of obtaining the bath correlation function might be, at least in some material geometries, preferable over computing the Green's function.
\subsection{Electric dipole coupled to the medium assisted field\label{dipole}}
Individual charged particles can be coupled to the medium assisted field in the same way as in regular QED. This allows us to find a model for a bound particle with mass $m$ and charge $Q$, interacting with the medium assisted field through the dipole coupling. The Schrödinger picture Hamiltonian of the model is written as $\hat{H}=\hat{H}_B+\hat{H}_S+\hat{H}_I$, where $\hat{H}_B$ is the field Hamiltonian (\ref{field_ham}), while the system and interaction Hamiltonians are
\begin{align}
    \hat{H}_S
    =\frac{\mathbf{\hat{p}}^{2}}{2m}+V(\mathbf{\hat{r}}),\quad
    \hat{H}_I=-\mathbf{\hat{d}}\cdot\mathbf{\hat{E}}(\mathbf{0}),\label{dipole_ham}
\end{align}
where $\mathbf{\hat{r}}$ is the position operator of the particle in the dipole's center of mass frame, while $\mathbf{\hat{p}}$ is the corresponding conjugate momentum operator. The dipole moment is $\mathbf{\hat{d}}=Q\mathbf{\hat{r}}$, and the potential $V(\mathbf{\hat{r}})$ accounts for the Coulomb interaction of the particle with the confining system. The Heisenberg equations of motion for the particle position and momentum are given in Appendix A.
\section{Non-Markovian quantum state diffusion\label{NMQSD}}
We now translate the dipole model into the language of NMQSD \cite{diosi_non-markovian_1998}, which is possible due to the linear coupling in (\ref{dipole_ham}). We start by writing the continuum-mode operators $\mathbf{\hat{f}}(\mathbf{r},\omega)$ and $\mathbf{\hat{f}}^\dagger(\mathbf{r},\omega)$ in terms of a discrete set of operators $\mathbf{\hat{c}}_\lambda$ and $\mathbf{\hat{c}}^\dagger_\lambda$ as
\begin{align*}
    \mathbf{\hat{f}}(\mathbf{r},\omega)=\sum_\lambda\Phi_\lambda(\mathbf{r},\omega)\mathbf{\hat{c}}_\lambda,
\end{align*}
where the scalar functions $\Phi_\lambda(\mathbf{r},\omega)$ satisfy the orthonormality conditions
\begin{align*}
    \int d^3\mathbf{r}\int_0^\infty d\omega\,\Phi_\lambda(\mathbf{r},\omega)\Phi_\sigma^*(\mathbf{r},\omega)&=\delta_{\lambda\sigma}, \\
    \sum_\lambda\Phi_\lambda(\mathbf{r},\omega)\Phi_\lambda^*(\mathbf{r'},\omega')&=\delta(\mathbf{r}-\mathbf{r'})\delta(\omega-\omega').
\end{align*}
Next, we will introduce the Bargmann coherent states for each mode $\lambda$ and spatial dimension $i$ as
\begin{align*}
    \ket{\vert z_{\lambda,i}} = \exp \left(  z_{\lambda,i} \hat{c}_{\lambda,i}^\dagger \right) \ket{0_{\lambda,i}},
\end{align*}
where $z_{\lambda,i}$ are complex numbers. In the case of zero temperature, the initial state of the total system is assumed to be factorized as $\ket{\Psi_0}=\ket{\psi_0}\ket{\mathbf{0}}$. The reduced state of the system can then be given as
\begin{align}
    \hat{\rho}_S(t)&=\operatorname{tr}_B[\ket{\Psi_t}\bra{\Psi_t}]=\int d\mu(\mathbf{z})\,\ket{\psi_t(\mathbf{z}^*)}\bra{\psi_t(\mathbf{z})}\nonumber \\
    &=\mathcal{M}[\ket{\psi_t(\mathbf{z}^*)}\bra{\psi_t(\mathbf{z})}],\label{density_matrix}
\end{align}
where $d\mu(\mathbf{z}) = \prod_\lambda \pi^{-3} e^{-|\mathbf{z}_\lambda|^2} d^3 \operatorname{Re}\mathbf{z}_\lambda \,d^3\operatorname{Im}\mathbf{z}_\lambda$ and $\ket{\psi_t(\mathbf{z}^*)}=\braket{\mathbf{z}||\Psi_t}$ with $\ket{|\mathbf{z}}=\ket{|\mathbf{z}_1,\mathbf{z}_2,\cdots}$. The last equality in (\ref{density_matrix}) defines the mean $\mathcal{M}[\dots]$ as an ensemble average over the coherent state labels $z_{\lambda,i}$, which are interpreted in a Monte-Carlo sense as Gaussian random variables with the statistics
\begin{align*}
    \mathcal{M}[z_{\lambda,i}]=\mathcal{M}[z_{\lambda,i}z_{\sigma,j}]=0, \quad
    \mathcal{M}[z_{\lambda,i}z_{\sigma,j}^*]=\delta_{ij}\delta_{\lambda\sigma}.
\end{align*}
The pure states $\ket{\psi_t(\mathbf{z}^*)}$ obey the linear NMQSD equation
\begin{align}
    \frac{d}{d t} &\ket{\psi_t(z^*)} = -\frac{i}{\hbar} \hat{H}_S \ket{\psi_t(z^*)} + \frac{1}{\hbar}\sum_i z_i^*(t) \hat{d}_i \ket{\psi_t(z^*)} \nonumber \\
    &- \frac{1}{\hbar}\sum_{i,j} \hat{d_i} \int_0^t ds\, \alpha_{ij}^{T=0}(t - s) \frac{\delta}{\delta z_j^*(s)} \ket{\psi_t(z^*)},\label{linear_NMQSD0}
\end{align}
where we have defined the Gaussian stochastic process
\begin{align*}
    z_i^*(t)=-i\sum_{\lambda,j}\int_0^\infty d\omega\int d^3\mathbf{r}\,\mathbf{G}_{ij}^{e*}(\mathbf{0},\mathbf{r},\omega)\Phi_\lambda^*(\mathbf{r},\omega)z_{\lambda,j}^*e^{i\omega t},
\end{align*}
which has the statistics
\begin{align*}
    \mathcal{M}[z_i(t)]&=\mathcal{M}[z_i(t)z_j(s)]=0, \nonumber \\
    \mathcal{M}[z_i(t)z_j^*(s)]&=\alpha_{ij}^{T=0}(t-s),
\end{align*}
with $\alpha_{ij}^{T=0}$ being the components of the bath correlation function (\ref{qcf}) in the zero temperature limit, which is consistent with the vacuum initial condition.

The linear form of the NMQSD equation is, however, not always practical as it does not preserve the norm of the states $\ket{\psi_t(z^*)}$, leading to unequal contribution in the ensemble average (\ref{density_matrix}). As an alternative, we may express the reduced density matrix as an average over normalized states as
\begin{align*}
    \hat{\rho}_S(t)=\mathcal{M}\left[\frac{\ket{\psi_t(\tilde{\mathbf{z}}^*)}\bra{\psi_t(\tilde{\mathbf{z}})}}{\braket{\psi_t(\tilde{\mathbf{z}})|\psi_t(\tilde{\mathbf{z}}^*)}}\right],
\end{align*}
where the states $\ket{\psi_t(\tilde{\mathbf{z}}^*)}$ obey the nonlinear NMQSD equation
\begin{align}
    \frac{d}{dt}&\ket{\psi_t(\tilde{z}^*)}=-\frac{i}{\hbar} \hat{H}_S \ket{\psi_t(\tilde{z}^*)} + \frac{1}{\hbar} \sum_{i}\tilde{z}_i^*(t) \hat{d}_i \ket{\psi_t(\tilde{z}^*)}\nonumber \\
    &- \frac{1}{\hbar}\sum_{i,j}( \hat{d}_i -\langle\hat{d}_i\rangle_t)\int_0^t ds\, \alpha_{ij}^{T=0}(t - s) \frac{\delta}{\delta \tilde{z}_j^*(s)} \ket{\psi_t(\tilde{z}^*)},\label{nonlinear_NMQSD0}
\end{align}
where we have defined the shifted noise as
\begin{align*}
    \tilde{z}_i^*(t)=z_i^*(t)+\frac{1}{\hbar}\sum_j\int_0^t ds\,\alpha_{ij}^{*T=0}(t-s)\langle\hat{d}_j\rangle_{s},
\end{align*}
and $\langle\dots\rangle_t=\bra{\psi_t(\tilde{\mathbf{z}})}\dots\ket{\psi_t(\tilde{\mathbf{z}}^*)}/\braket{\psi_t(\tilde{\mathbf{z}})|\psi_t(\tilde{\mathbf{z}}^*)}$.

The above zero temperature case can be generalized to include non-zero temperatures with the initial state of the total system given as $\ket{\psi_0}\bra{\psi_0}\hat{\rho}_T$. The system state can be propagated similarly as in the zero temperature case by using the thermofield method \cite{ritschel_non-markovian_2015}, which allows us to write both the linear (\ref{linear_NMQSD0}) and nonlinear (\ref{nonlinear_NMQSD0}) NMQSD equations for the system state in the same way, but with the non-zero temperature bath correlation function (\ref{qcf}). As an alternative to the thermofield method, the effect of the finite temperature could also be incorporated into the zero temperature NMQSD equations by introducing an additional noise process accounting for the thermal effects \cite{hartmann_exact_2017}.

The functional derivative terms in both the linear and nonlinear NMQSD equations make them very difficult to handle directly. This term can be simplified in some simple yet nontrivial special cases, e.g. for a harmonic oscillator, which we will study in Sec. \ref{osc}. More generally, one can employ the hierarchy of pure states method \cite{suess_hierarchy_2014}, which is numerically exact and applicable to a large range of problems.
\section{Harmonic oscillator in a homogeneous material medium\label{osc}}
As a proof-of-concept of our approach, we consider the special case of a one-dimensional harmonic oscillator embedded in a homogeneous dissipative material medium. In this case, the NMQSD equation can be simplified into a set of ordinary differential equations \cite{diosi_non-markovian_1998}. The bath correlation function is known analytically for a homogeneous medium. We solve these equations and compare the results to those obtained from the Heisenberg equations given in Appendix A.
\subsection{Gaussian wave packet dynamics in NMQSD}
In the one-dimensional case we have the system Hamiltonian $\hat{H}_S=\frac{\hat{p}^2}{2m}+\frac12 m\Omega^2\hat{r}^2$, where $\Omega$ is the natural frequency of the oscillator. The interaction Hamiltonian is $\hat{H}_I=-Q\hat{r}\hat{E}(0)$. Following \cite{link_stochastic_2022,Strunz_1999}, the functional derivative can be, in the case of an integrable system, simplified using the ansatz
\begin{align}
    \frac{\delta}{\delta z^*(s)} \ket{\psi_t(z^*)}=\hat{\mathcal{O}}(t,s,z^*) \ket{\psi_t(z^*)},\label{ansatz}
\end{align}
with the initial condition $\hat{\mathcal{O}}(t,t,z^*)=\frac{Q}{\hbar}\hat{r}$, allowing us to write the nonlinear NMQSD equation (\ref{nonlinear_NMQSD0}) as
\begin{align}
    \frac{d}{d t} \ket{\psi_t(\tilde{z}^*)} = &-\frac{i}{\hbar} \hat{H}_S \ket{\psi_t(\tilde{z}^*)} + \frac{Q}{\hbar} \tilde{z}^*(t) \hat{r} \ket{\psi_t(\tilde{z}^*)}\nonumber \\
    &- \frac{Q}{\hbar} (\hat{r}-\langle\hat{r}\rangle_t)\hat{\bar{\mathcal{O}}}(t,\tilde{z}^*) \ket{\psi_t(\tilde{z}^*)},\label{nonlinar_NMQSD_ansatz}
\end{align}
where 
\begin{align*}
    \hat{\bar{\mathcal{O}}}(t,z^*)=\int_0^tds\,\alpha(t-s)\hat{\mathcal{O}}(t,s,z^*).
\end{align*}
The operator $\hat{\mathcal{O}}$ is chosen in the case of the harmonic oscillator as
\begin{align*}
    \hat{\mathcal{O}}(t,s,z^*)=A(t,s)\hat{r}+B(t,s)\hat{p}+\int_0^tds'\,j(t,s,s')z^*(s'),
\end{align*}
with the initial conditions $A(t,t)=Q/\hbar$, $B(t,t)=0$ and $j(t,t,s')=0$. This particular model can be solved with a Gaussian wave-packet ansatz 
\begin{align}
    \psi(x,t,\tilde{z}^*)=\braket{x|\psi_t(\tilde{z}^*)}=e^{a(t)x^2+b(t)x+c(t)},\label{gaussian_state}
\end{align}
where $\operatorname{Re}a(t)<0$. 
The expectation values and covariance matrix elements for position and momentum are then given as
\begin{align}
    \langle\hat{r}\rangle_t&=-\frac{\operatorname{Re}b}{2\operatorname{Re}a},\label{r}\\
    \langle\hat{p}\rangle_t&=\hbar\operatorname{Im}b-\frac{\hbar\operatorname{Im}a\operatorname{Re}b}{\operatorname{Re}a}, \label{p}\\
    \langle\hat{r}\hat{r}\rangle_t-\langle\hat{r}\rangle_t^2&=-\frac{1}{4\operatorname{Re}a}, \label{rr}\\
    \langle\hat{p}\hat{p}\rangle_t-\langle\hat{p}\rangle_t^2&=-\frac{\hbar^2|a|^2}{\operatorname{Re}a}, \label{pp}\\
    \langle\hat{r}\hat{p}\rangle_t-\langle\hat{r}\rangle_t\langle\hat{p}\rangle_t&=\frac{i\hbar}{2}-\frac{\hbar\operatorname{Im}a}{2\operatorname{Re}a}.\label{rp}
\end{align}
The equations used to determine $a(t)$ and $b(t)$ are given in Appendix B. Since function $a(t)$ turns out to be independent of the noise, the covariance matrix elements (\ref{rr})-(\ref{rp}) are deterministic.
\subsection{Homogeneous material medium}
We will compute both the bath correlation function and the Heisenberg equation integral kernel $\mathbf{L}(t)$ in (\ref{kernel_L}) using the imaginary part of the dyadic Green's function $\mathbf{G}(\omega)$, which is analytically known in the case of a homogeneous medium. It turns out to be singular for dissipative media, but we may give it in a regularized form as \cite{barnett_decay_1996}
\begin{align*}
    \operatorname{Im}\mathbf{G}_{ij}(\omega)=\frac{ c^2\operatorname{Im}\varepsilon(\omega)}{3R^3\mu |\varepsilon(\omega)|^2\omega^2}\delta_{ij}+\frac{\omega}{6\pi c}\operatorname{Re}\sqrt{\mu\varepsilon(\omega)}\delta_{ij},
\end{align*}
where $R$ is the regulator. We also use the Lorentzian model for permittivity
\begin{align*}
    \varepsilon(\omega)=1+\frac{\omega_p^2}{\omega_0^2-\omega^2-i\omega\gamma},
\end{align*}
where $\omega_0$ is the resonance frequency, $\omega_p$ the plasma frequency and $\gamma$ the damping constant. The bath correlation function (\ref{qcf}) is then written in the one-dimensional case as
\begin{align}
    \alpha(\tau)=\int_{-\infty}^\infty d\omega\,J(\omega)e^{-i\omega\tau},\label{bath_cf}
\end{align}
where the spectral density is given as
\begin{align*}
    J(\omega)=&\frac{\hbar\mu^2}{2\pi\varepsilon_0c^2}\left(\frac{ c^2\operatorname{Im}\varepsilon(\omega)}{3R^3\mu |\varepsilon(\omega)|^2}+\frac{\omega^3}{6\pi c}\operatorname{Re}\sqrt{\mu\varepsilon(\omega)}\right)\nonumber \\
    &\times\left(\coth\left(\frac{\beta\hbar\omega}{2}\right)+1\right)u(\omega),
\end{align*}
where $u(\omega)=\exp(-\omega^2/\omega_c^2)$ is a Gaussian cutoff function with cutoff scale $\omega_c$, which we need to add in order to make the integral convergent. This is justified since the main contribution to the systems dynamics comes from frequencies near the resonance frequency $\Omega$. The Heisenberg equations that we compare the NMQSD approach to are given in Appendix A.
\subsection{Numerical simulations}
\begin{figure*}
    \includegraphics[width=1\linewidth]{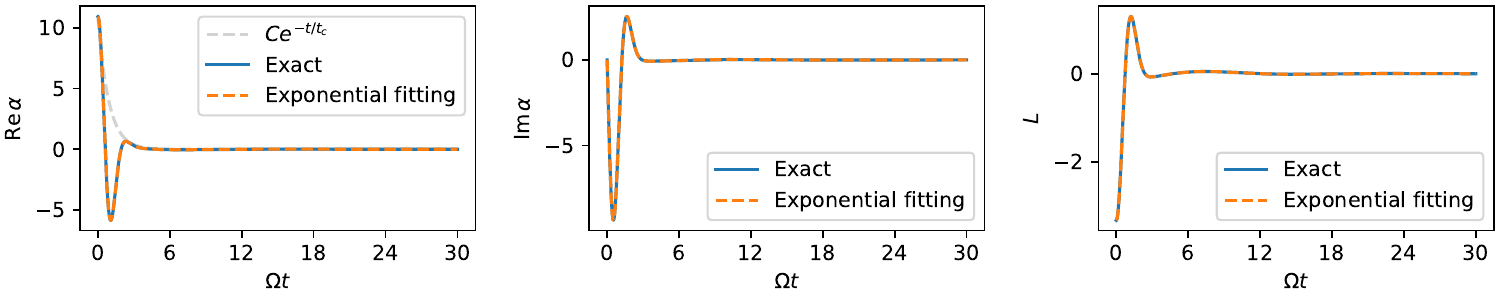}
    \caption{The real (left) and imaginary (center) parts of the bath correlation function $\alpha(t)$ and the Heisenberg memory kernel $L(t)$ (right) as functions of $\Omega t$. Solid blue curves are evaluated from equations $\eqref{bath_cf}$ and \eqref{L_example}. Dashed orange curves show the exponential fit with five terms for $\alpha(t)$ and seven terms for $L(t)$. The gray dashed curve in the left panel is the reference decay $C e^{-t/t_c}$ with $C=10.8$ and $t_c = 0.3$.}
    \label{alpha_L}
\end{figure*}

\begin{figure}
    \centering
    \includegraphics[width=0.9\linewidth]{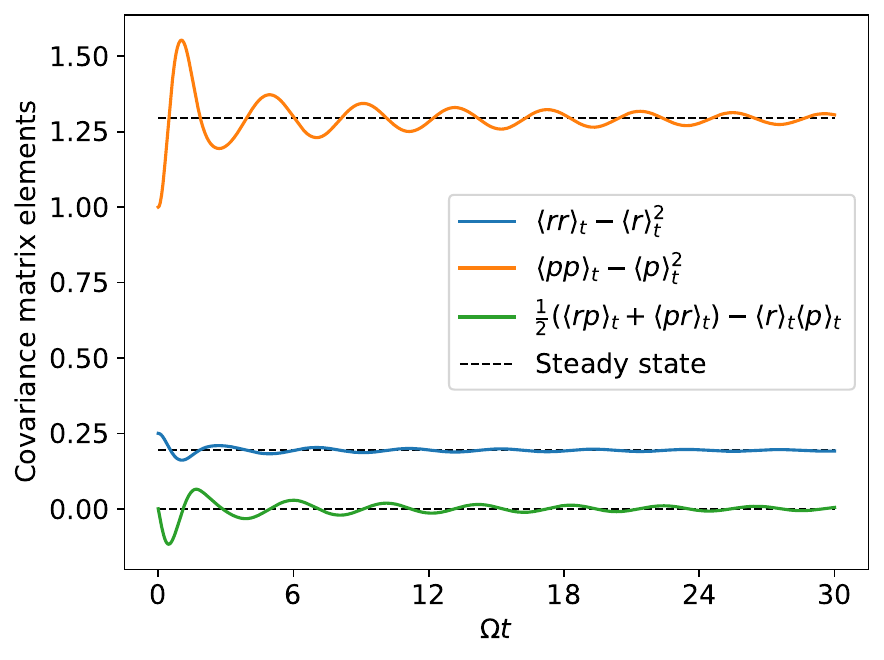}
    \caption{The covariance matrix elements and their steady state values. The solid curves show the position variance (blue), momentum variance (orange) and real part of their covariance (green). The horizontal dashed lines are their steady state values.}
    \label{Covariances}
\end{figure}

\begin{figure}
    \centering
    \includegraphics[width=0.9\linewidth]{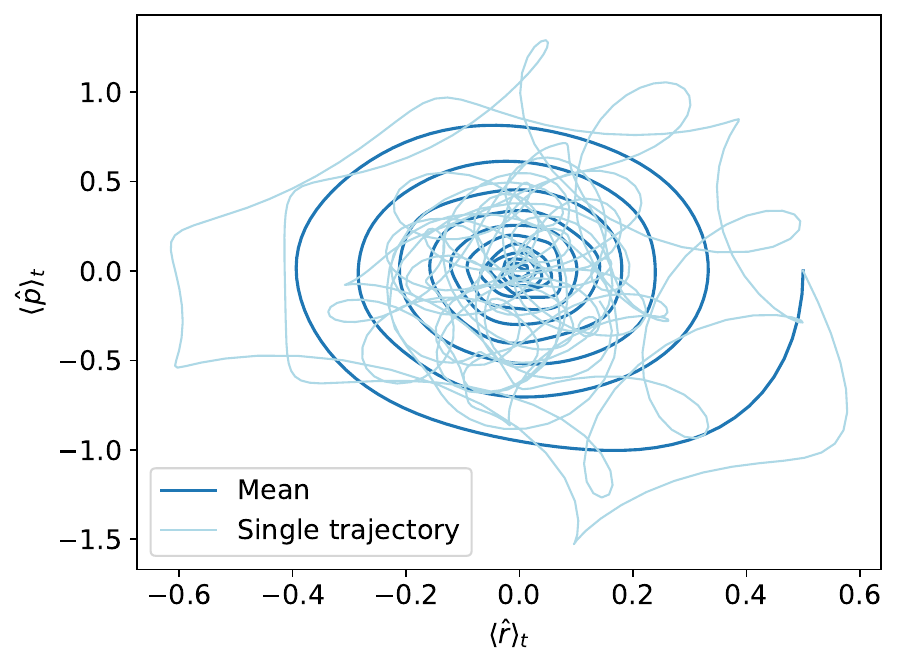}
    \caption{Phase space evolution of the wave packet center, starting at $(\langle \hat r \rangle_0, \langle \hat p \rangle_0 ) = (\frac12,0)$. The light blue curve shows $(\langle \hat r \rangle_t, \langle \hat p \rangle_t)$ for one NMQSD trajectory. The dark blue curve shows the mean position and momentum over 1000 trajectories.}
    \label{phase}
\end{figure}

\begin{figure}
    \includegraphics[width=0.9\linewidth]{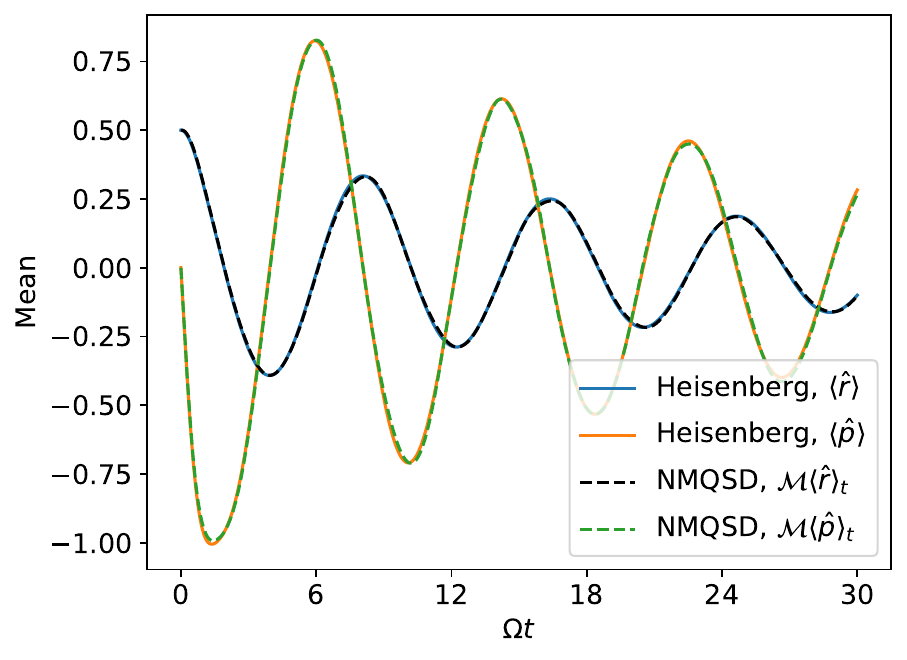}
    \caption{Mean position and momentum of the harmonic oscillator as functions of $\Omega t$. The solid curves show the Heisenberg solutions of equations \eqref{Heisenberg_thermal_r} and \eqref{Heisenberg_thermal_p} for position (blue) and momentum (orange). The dashed curves show the corresponding means over 1000 NMQSD trajectories for position (black) and momentum (green).}
    \label{r_p_mean}
\end{figure}

The simulations were done with the parameter values $Q=m=\mu=c=\varepsilon_0=R=\hbar=\omega_0=\omega_p=\gamma=1$, $\beta=2$, $\omega_c=2\Omega$, $\Omega=3$, and the initial values $a(0)=-1$ and $b(0)=1$, corresponding to $\langle r(0)\rangle=1/2$ and $\langle p(0)\rangle=0$ in the Heisenberg equations (\ref{Heisenberg_thermal_r}) and (\ref{Heisenberg_thermal_p}). The initial state of the system is a squeezed coherent state $\hat{S}(\xi)\hat{D}(\eta)\ket{0}$ with displacement $|\eta|=\sqrt{3}/2$ and squeezing parameter $\xi\approx0.20$. The average number of photons of frequency $\Omega$ in the bath is $\bar{n}_T(\Omega)\approx0.002$. In Fig. \ref{alpha_L}, we have plotted the real and imaginary parts of the bath correlation function (\ref{bath_cf}) and the Heisenberg memory kernel (\ref{L_example}). The bath correlation function is fitted with a sum of five complex exponential functions using the matrix pencil method \cite{sarkar_using_1995}, and similarly the kernel is fitted with seven terms. In order to gauge the timescale of the correlations, the real exponential function $Ce^{-t/t_c}$ with $C=10.8$ and timescale $t_c=0.3$ is plotted on the left graph. The other two graphs have the same timescale. The deterministic covariance matrix elements (\ref{rr})-(\ref{rp}) are given in Fig. \ref{Covariances}, with the dashed lines representing the corresponding steady state values. In the steady state the system thermalizes, displacement vanishes and the trajectory squeezing sets at $\xi\approx0.08$. Using (\ref{r}) and (\ref{p}), the phase space evolution of a single NMQSD trajectory and the mean of 1000 trajectories is given in Fig. \ref{phase}. Finally, in Fig. \ref{r_p_mean}, the mean NMQSD solutions are compared to the solutions of the Heisenberg equations (\ref{Heisenberg_thermal_r}) and (\ref{Heisenberg_thermal_p}), showing good agreement. 
\section{Conclusions\label{conclusions}}
In this work, we introduced the NMQSD approach to studying quantum emitters in macroscopic material environments characterized by the electric permittivity. We showed that the bath correlation function needed by NMQSD can be obtained from classical electrodynamics simulations in a way that might be simpler than the computation of the dyadic Green's function, especially for more complicated material geometries. The NMQSD equations can then be used to study dipole emitters with any potential $V(\mathbf{\hat{r}})$. In order to test the basic functionality of our approach, we solved the NMQSD equations in the special case of a one-dimensional harmonic oscillator in a homogeneous material medium and compared the results with those obtained from the corresponding Heisenberg equations. Since the two approaches agreed well, we conclude that the basic idea of our approach is sound. These results are an encouraging starting point for future work where we study more complex cases where the exact dyadic Green's function is not available in closed form. Then, the methods presented in Sec. \ref{thermal_stats} or, similar methods, need to be used to compute the quantum bath correlation function and the efficacy of the approach presented in this work can be assessed in comparison to other methods.
\begin{acknowledgments}
S.T. and K.L. acknowledge the financial support of the Finnish Ministry of Education and Culture through the Quantum Doctoral Education Pilot Program (QDOC VN/3137/2024-OKM-4). K.L acknowledges the financial support from the Emil Aaltonen foundation. K.L. acknowledges Walter T. Strunz for many fruitful discussions on this topic.
\end{acknowledgments}

\appendix

\section{Heisenberg equations of motion}
The Heisenberg equations of motion for position and momentum are given for the dipole model of Sec. \ref{dipole}. as
\begin{align}
    \mathbf{\dot{\hat{r}}}(t)=&\frac{\mathbf{\hat{p}}(t)}{m},\label{heisenberg_r}\\
    \mathbf{\dot{\hat{p}}}(t)=&\frac{1}{i\hbar}[\mathbf{\hat{p}},V(\mathbf{\hat{r}})]+\frac{1}{m}\int_{0}^t dt'\,\mathbf{L}(t-t')\cdot\mathbf{\hat{p}}(t')\nonumber \\
    &+Q\mathbf{\hat{E}}(\mathbf{0},t)
    +\mathbf{L}(t)\cdot\mathbf{\hat{r}}(0)-\mathbf{L}(0)\cdot\mathbf{\hat{r}}(t),\label{langevin_L_3D}
\end{align}
where the integral kernel reads
\begin{align}
    \mathbf{L}(t)=-\frac{Q^2\mu^2}{\pi\varepsilon_0c^2}\int_{-\infty}^\infty d\omega\,\omega\operatorname{Im}\mathbf{G}(\omega)e^{-i\omega t}.\label{kernel_L}
\end{align}
Equation (\ref{langevin_L_3D}) can be interpreted as a generalized Langevin equation with the free field $\mathbf{\hat{E}}(\mathbf{0},t)$ playing the role of the noise. For the purposes of Sec. \ref{osc}, we restrict to the one-dimensional harmonic oscillator model with a homogeneous material medium and take the mean $\langle\dots\rangle=\operatorname{tr}[\dots \hat{\rho}_S\hat{\rho}_T]$, such that the Heisenberg equations (\ref{heisenberg_r}) and (\ref{langevin_L_3D}) are written as
\begin{align}
    \langle\dot{\hat{r}}(t)\rangle&=\frac{\langle\hat{p}(t)\rangle}{m},\label{Heisenberg_thermal_r} \\
    \langle\dot{\hat{p}}(t)\rangle&=-m\Omega^2\langle\hat{r}(t)\rangle+\frac{1}{m}\int_0^tdt'\,L(t-t')\langle\hat{p}(t')\rangle \nonumber \\
    &\ \ \ +L(t)\langle\hat{r}(0)\rangle-L(0)\langle\hat{r}(t)\rangle,\label{Heisenberg_thermal_p}
\end{align}
where the kernel is given as
\begin{align}
    L(t)=\int_{-\infty}^\infty d\omega\,J_L(\omega)e^{-i\omega t},\label{L_example}
\end{align}
where
\begin{align*}
    J_L(\omega)=-\frac{Q^2\mu^2}{\pi\varepsilon_0c^2}\left(\frac{ c^2\operatorname{Im}\varepsilon(\omega)}{3R^3\mu\omega |\varepsilon(\omega)|^2}+\frac{\omega^2}{6\pi c}\operatorname{Re}\sqrt{\mu\varepsilon(\omega)}\right)u(\omega).
\end{align*}
The kernel $L(t)$ can be fitted with a sum of exponential functions, allowing us to write the integro-differential equation (\ref{Heisenberg_thermal_p}) as a set of ordinary differential equations.
\section{Harmonic oscillator NMQSD equation}
The equations governing the evolution of the operator $\hat{\mathcal{O}}$ in (\ref{ansatz}) can be found by enforcing the consistency condition
\begin{align*}
    \frac{\partial}{\partial t}\frac{\delta}{\delta z^*(s)} \ket{\psi_t(z^*)}=\frac{\delta}{\delta z^*(s)}\frac{\partial}{\partial t} \ket{\psi_t(z^*)}.
\end{align*}
Furthermore, if we fit the bath correlation function with a sum of complex exponential functions as
\begin{align*}
    \alpha(t-s)=\sum_{a=1}^N\alpha^a(t-s)=\sum_{a=1}^NG^ae^{-W^a(t-s)},
\end{align*}
with $G^a,W^a\in\mathbb{C}$, we find the set of equations for the functions appearing in the NMQSD equation (\ref{nonlinar_NMQSD_ansatz}) as
\begin{align}
    \frac{\partial A^a(t)}{\partial t}=&\,\frac{Q}{\hbar}G^a-W^a A^a(t)+ m\Omega^2B^a(t)\nonumber \\
    &-2i QA(t)B^a(t)+i QB(t)A^a(t)
    -\frac{Q}{\hbar}j^a(t),\label{A} \\
    \frac{\partial B^a(t)}{\partial t}=&-W^aB^a(t)-\frac{1}{m}A^a(t)-i QB(t)B^a(t),\label{B} \\
    \frac{\partial j^{ab}(t)}{\partial t}=&-W^bj^{ab}(t)-W^aj^{ab}(t)+i QG^aB^b(t)\nonumber\\
    &-i QB^b(t)j^{a}(t),\label{j}
\end{align}
where $X^a(t)=\int_0^tds\,\alpha^a(t-s)X(t,s)$, for $X=A,B$ and $j^a(t)=\sum_bj^{ab}(t)=\sum_b\int_0^tds\int_0^tds'\,\alpha^a(t-s)\alpha^b(t-s')j(t,s',s)$. Putting the Gaussian ansatz state (\ref{gaussian_state}) into (\ref{nonlinar_NMQSD_ansatz}) yields the equations for $a(t)$ and $b(t)$ as
\begin{align}
    \frac{\partial}{\partial t}a(t)&=\frac{2i\hbar}{m}a(t)^2-\frac{i}{2\hbar}m\Omega^2-\frac{Q}{\hbar}A(t)+2i QB(t)a(t),\label{a} \\
    \frac{\partial}{\partial t}b(t)&=\frac{2i\hbar}{m}a(t)b(t)+\frac{Q}{\hbar}\tilde{z}^*(t)+i QB(t)b(t)\nonumber \\
    &\ \ \ -\frac{Q}{\hbar}M(t,\tilde{z}^*)+\frac{Q}{\hbar}A(t)\langle\hat{r}\rangle_t-2i QB(t)a(t)\langle\hat{r}\rangle_t,\label{b}
\end{align}
where we have defined $M(t,\tilde{z}^*)=\int_0^tds\,j(t,s)\tilde{z}_t^*(s)$, with
\begin{align*}
    \tilde{z}_t^*(s) = z^*(s) + \frac{Q}{\hbar}\int_0^t ds' \alpha^*(s - s') \langle \hat{r} \rangle_{s'}.
\end{align*}
$M(t, \tilde{z}^*)$ obeys the equation
\begin{align}
    \frac{d}{d t}M^a(t,\tilde{z}^*)=&-W^aM^a(t,\tilde{z}^*)+i QB^a(t)\tilde{z}_t^*(t)\nonumber\\
    &-i QB^a(t)M(t,\tilde{z}^*)+\frac{Q}{\hbar}\sum_{b}\langle\hat{r}\rangle_tj^{ba}(t).\label{M_equation}
\end{align}
Furthermore, the shifted noise can be written as $\tilde{z}_t^*(t)=z^*(t)+\sum_ad^a(t)$, where $d^a(t)$ obey the differential equation
\begin{align}
    \frac{\partial}{\partial t}d^a(t)=\frac{Q}{\hbar}G^{*a}\langle\hat{r}\rangle_t-W^{*a}d^a(t).\label{d}
\end{align}
Noting that the equation for $a(t)$ (\ref{a}) is independent of the noise, the covariance matrix elements (\ref{rr})-(\ref{rp}) are therefore deterministic. The evolution of $c(t)$ is irrelevant as it only affects the global phase and the norm. The nonlinear NMQSD equation is thus written as a set of ordinary differential equations (\ref{A})-(\ref{j}) and (\ref{a})-(\ref{d}), driven by the colored noise $z^*(t)$.

\bibliography{refs}

\end{document}